\documentclass[12 pt]{extarticle}
\usepackage{amsmath}
\usepackage{amssymb}
\usepackage[a4paper, total={6in, 9in}]{geometry}
\usepackage{amsthm,url,tikz}
\usepackage[utf8]{inputenc}
\usepackage[english]{babel}
\usepackage{graphicx}
\usepackage{hyperref}
\usepackage{adjustbox}
\numberwithin{equation}{section}
\usepackage{makecell}
\usepackage{bm}
\usepackage{xcolor}

\usepackage{enumerate}
\usepackage[nottoc,notlot,notlof]{tocbibind} 

\newtheorem{theorem}{Theorem}[section]
\newtheorem{proposition}[theorem]{Proposition}
\newtheorem{corollary}[theorem]{Corollary}
\newtheorem{lemma}[theorem]{Lemma}

\theoremstyle{definition} 
\newtheorem{definition}{Definition}[section] 
\newtheorem{remark}{Remark}[section] 
\newtheorem{example}{Example}[section]

\title{A General Construction of Non-GRS MDS Codes via Modified RS Matrices}

\author{Kanat Abdukhalikov \\	
Department of Mathematical Sciences, \\
UAE University, PO Box 15551, Al Ain, UAE\\
Email: abdukhalik@uaeu.ac.ae \bigskip  \\  
Gyanendra K. Verma \\	
Department of Electrical Communication Engineering, \\
Indian Institute of Science, Karnataka 560012, India\\
Email:  gkvermaiitdmaths@gmail.com}

\date{}

\begin{document}
	\maketitle
\begin{abstract} 
In this work, we investigate a general framework for constructing non-generalized Reed-Solomon codes by replacing the consecutive exponent patterns in the generator matrices of RS codes with arbitrary exponent sets, together with their extended codes. For these families of codes, we explicitly determine parity-check matrices and establish necessary and sufficient conditions for the codes to attain the MDS property. We further derive sufficient conditions on the underlying exponent sets that guarantee the resulting MDS codes are not equivalent to GRS codes. We present several explicit examples to illustrate the constructions. Our approach unifies and substantially generalizes several existing constructions of non-GRS MDS codes, providing a common framework for their systematic construction and analysis.
\end{abstract}

\section{Introduction}
Throughout the paper, we use $\mathbb{F}_q$ to denote a finite field of cardinality $q$, where $q$ is a prime power. A linear subspace $C\subseteq \mathbb{F}_q^n$ of dimension $k$ is called a linear code of length $n$ with parameters $[n,k,d]$, where $d$ is the minimum Hamming distance of $C$. The minimum distance of a code determines its error-detection and correction capabilities. The parameters of a linear code $C$ satisfy the well-known Singleton bound $d\leq n-k+1$. A code satisfying $d=n-k+1$ is called a maximum distance separable (MDS) code. For a given code parameter, an MDS code provides the maximum possible error-detection and error-correction against errors during transmission of the code over a noisy channel.
Moreover, MDS codes have found diverse applications in areas such as distributed storage systems, combinatorial designs, finite geometry, random error channels, and secret-sharing schemes (see \cite{Cadambe2011,Hirschfeld1998,Macwilliams1977,Sakakibara2013}). Due to these applications, the properties of MDS codes have been extensively investigated, including their existence, classification, and balanced variants \cite{Dau2013,Dau2014,Kokkala2014}.

Beyond coding theoretical advantages, MDS codes have a deep connection with finite geometry. In particular, projective equivalence classes of arcs of size $n$ in projective space $PG(k-1,q)$ are in one-to-one correspondence with monomial  equivalence classes of MDS codes over $\mathbb{F}_q$ of length $n$ and dimension $k$ (see \cite{Ball2019}). A conjecture on the size of an arc in $PG(k-1,q)$ due to Segre \cite{Segre1955} states that for $3 \leq k \leq q-1$, an arc in $PG(k-1,q)$
 has size at most $q+1$ except for the case when $q$ is even and $k\in \{3,q-1\}$ where arcs of size $q+2$ exist. The conjecture is widely known as the MDS conjecture. Its coding theory formulation states that for an $[n,k,d]$ MDS code where $3\leq d< n$, the length $n$ satisfies $n \le q+1$, unless $k \in \{3, q-1\}$ and $q$ is even, in which case $n \le q+2$. Several special cases of the MDS conjecture have been proved in the literature. In particular, Ball \cite{Ball2012} proved the conjecture for finite fields of prime order. Nevertheless, the conjecture remains unresolved in its full generality.  For a detailed overview of the conjecture and a comprehensive discussion of its current status, we refer the reader to \cite{Ball2019}. 
 
 A well-known family of MDS codes is generalized Reed-Solomon (GRS) codes \cite{Macwilliams1977}. Over a finite field $\mathbb{F}_q$, GRS codes can have a length of at most $q+1$, and the GRS codes attaining the length $q+1$ correspond to normal rational curves in finite projective space $PG(k-1,q)$. 
Notably, up to duality, the known examples of $(q+1)$-arcs in $\mathrm{PG}(k-1,q)$ that are not normal rational curves include nonconic ovals for $k=3$ and $q$ even, nonclassical Segre arcs for $k=4$ and $q=2^m$ \cite{Casse1982}, and the exceptional $10$-arc in $\mathrm{PG}(4,9)$ discovered by Glynn \cite{Glynn1986}. 
This observation motivates the conjecture  \cite{Ball2019} that, for $6\leq k\leq q-5$, every $(q+1)$-arc in $PG(k-1,q)$ is a normal rational curve and hence corresponds to a GRS code. In view of these results and conjectures, the investigation of MDS codes that are not equivalent to GRS codes constitutes an important research direction, both from the perspective of the classification of arcs in finite projective spaces and from that of cryptographic applications.  In particular, non-GRS MDS codes have applications in providing resistance against Sidelnikov-Shestakov and Wieschebrink attacks in cryptographic systems, where GRS codes do not offer such cryptographic security \cite{beelen2018,Lavauzelle2019}.
 Formally, MDS codes that are not  (monomial) equivalent to GRS codes are called non-generalized Reed-Solomon (non-GRS) MDS codes.

Non-GRS MDS codes were first explored by Roth and Lempel \cite{Roth1989} in 1989, who constructed such codes by modifying the generator matrices of GRS codes and their extensions. Later, Beelen et al. \cite{beelen2018,Beelen2022} introduced the class of twisted Reed-Solomon (TRS) codes and demonstrated that it contains MDS codes that are not GRS codes. They also showed applications of non-GRS MDS codes in cryptography \cite{beelen2018}. These developments have stimulated considerable research interest in the construction and characterization of non-GRS MDS codes. More recently, several families of non-GRS MDS codes have been investigated using a variety of algebraic and combinatorial techniques; see, for example, \cite{Abdukhalikov2025nonrs,abdukhalikov2026,bhagat2026chordal,bhagat2025,Jin2024,Li2024,Liu2025,Liu2024,Wu2024,Zhi2025} and the references therein.

Deleting  the penultimate row of an RS generator matrix and extending the resulting code yields families of non-GRS
MDS codes and NMDS codes \cite{Han2024,Li2024,Zhi2025}. 
A more general construction was investigated in \cite{Abdukhalikov2025nonrs,Jin2024}, where an arbitrary row of the RS generator matrix is deleted, followed by an appropriate extension of the resulting codes. For these constructions, the authors established necessary and sufficient conditions under which the resulting codes are MDS and not equivalent to GRS codes. They also provided explicit parameter families satisfying these conditions, thereby constructing concrete examples of non-GRS MDS codes. More recently, Abdukhalikov and Verma \cite{abdukhalikov2026} extended this construction further by deleting arbitrarily two rows from the generator matrix of a RS code. Their approach leads to new families of non-GRS MDS codes.

Building on the previous developments, we investigate a broader class of codes obtained by replacing the consecutive exponents in the generator matrix of a GRS code with arbitrary exponent sets, together with their extended codes. This construction provides a unified framework that encompasses and generalizes several previously studied constructions. For these codes, we explicitly determine parity-check matrices and establish necessary and sufficient conditions under which they are MDS. In addition, we derive constraints on the underlying exponent sets that ensure the resulting MDS codes are not equivalent to GRS codes. Thus, our approach develops the constructions considered in \cite{Abdukhalikov2025nonrs,abdukhalikov2026,Jin2024,Wan2026,Wu2024,Zhi2025} in a unified and more general setting, allowing the exponents in the generator matrix to be chosen arbitrarily. 
Among the existing literature, \cite{Jin2024,Wan2026} are particularly closely related to this work; however, the work in \cite{Jin2024} does not establish a characterization of the MDS property for arbitrary exponent sets, nor does it provide explicit parity-check matrices. Similarly, Wan and Zhu~\cite{Wan2026} studied deleted generalized Reed–Solomon codes obtained by deleting $l$ exponents, $l<k$, in the range from $0$ to $k+l-1$ establishing non-GRS conditions for these cases only (so cases with $l\ge k$ are not considered). In this work, we extend the construction to arbitrary deletion exponents in full generality, including cases beyond those considered by Wan and Zhu. We provide a unified Schur-function characterization of the MDS property and a uniform sufficient condition for the non-GRS property, improving the known parameter range for two deletions. Furthermore, we investigate a second successive extension, not addressed in~\cite{Wan2026}, and provide its parity-check matrix and necessary and sufficient MDS conditions. Collectively, the work broadens the existing constructions and criteria for non-GRS MDS codes.

The remainder of the paper is organized as follows. In Section \ref{pre}, we recall the necessary preliminaries, including the basic definitions and notation used throughout the paper. In Section \ref{firstfam}, we introduce the code $C(I)$ constructed by replacing the consecutive exponents in the generator matrix of a GRS code with an arbitrary exponent set $I$, and we explicitly determine a parity-check matrix for this code. In Section \ref{sec-mds-nongrs}, we establish necessary and sufficient conditions for $C(I)$ being MDS. Furthermore, we impose sufficient conditions on the exponent set $I$ to guarantee that the resulting code is non-GRS, and provide several examples illustrating these constructions. In Section \ref{sec-extended code}, we study two classes of extended codes arising from $C(I)$. For each class, we explicitly determine parity-check matrices and establish necessary and sufficient conditions for the resulting codes to be MDS.

\section{Preliminaries}\label{pre}
Throughout the paper, we denote $\mathbb{F}_q$, a finite field with $q$ elements, where $q$ is a prime power, and $\mathbb{F}_q^*=\mathbb{F}_q\setminus\{0\}$. A $k\times n$ matrix $G$ is called a generator matrix for a linear code $C$ with parameters $[n,k]$ if the rows of $G$ form a basis of $C$. Two codes $C_1,C_2\subseteq \mathbb{F}_q^n$ are said to be (monomial) equivalent if $C_1$ can be obtained from $C_2$ by permutation of coordinates and multiplying coordinates by a nonzero scalar. The dual of $C$ is defined as
$$C^{\perp}=\{y\in \mathbb{F}_q^n: \langle c,y\rangle=0, \forall c\in C\},$$
where $\langle c,y\rangle=\sum_{i=1}^nc_iy_i$ is the Euclidean inner product. 
The Singleton bound states that $d \le n-k+1$, where $d$ is the Hamming distance of $C$, defined as
$$d(C)=\min_{0\neq c\in C}\{wt(c): wt(c)=\text{number of nonzero coordinates in } c\}.$$
The code $C$ is said to be an MDS code if $d=n-k+1$. 
 A well-known class of MDS codes is generalized Reed-Solomon (GRS) codes defined as follows.
\begin{definition}
For $n\leq q+1$, let $\Lambda=\{\alpha_1,\alpha_2,\dots, \alpha_n\}\subseteq \mathbb{F}_q \cup \infty$ and $v=(v_1,v_2,\dots,v_n)\in (\mathbb{F}_q^*)^n$. The generalized Reed-Solomon (GRS) code is defined as 
$$GRS(n,k,\Lambda,v)=\{(v_1f(\alpha_1),v_2f(\alpha_2),\dots,v_nf(\alpha_n)) \mid  f(x)\in \mathbb{F}_q[x], \deg(f(x))\le k-1\},$$ 
with the convention that, for $f(x)=\sum_{i=0}^{k-1}f_ix^i$, $f(\infty)=f_{k-1}.$ 
\end{definition}
In particular, when $v=(1,1,\dots,1)$ 
the code is called a Reed-Solomon (RS) code denoted by $RS(n,k,\Lambda)$. Note that the code $GRS(n,k,\Lambda,v)$ and $RS(n,k,\Lambda)$ are equivalent.  A generator matrix for $GRS(n,k,\Lambda,v)$ code is 
$$G=\begin{bmatrix}
    v_1&v_2& \dots &v_n\\
    v_1\alpha_1& v_2\alpha_2& \dots&v_n\alpha_n\\
    v_1\alpha_1^2& v_2\alpha_2^2& \dots&v_n\alpha_n^2\\
    \vdots &\vdots &\dots&\vdots\\
    v_1\alpha_1^{k-1}& v_2\alpha_2^{k-1}& \dots&v_n\alpha_n^{k-1}
\end{bmatrix}_{k\times n},$$
where in case $\alpha_i =\infty$ for some $1\leq i\leq n$, the $i$-th column of the matrix $G$ is the column $(0,0,\dots,v_i)^T$. 

\begin{definition}\label{nongrs} 
A non-GRS MDS code is an MDS code that is not equivalent to a GRS code. 
\end{definition}
The Schur (Hadamard) product (for details, see \cite{horn2013}) of two vectors $x=(x_1,x_2,\dots,x_n)$ and $y=(y_1,y_2,\dots,y_n)$ in $\mathbb{F}_q^n$ is defined as 
$$x\star y=(x_1y_1,x_2y_2,\dots,x_ny_n).$$
Let $C_1, C_2$ be codes of the same length $n$. 
Then the Schur product $C_1\star C_2$ is defined as
$$C_1\star C_2=\text{span}_{\mathbb{F}_q}\{c_1\star c_2: c_1\in C_1, c_2\in C_2\}.$$

If $C_1=C_2$, then the Schur product is called the Schur square. The following lemma provides a characterization of GRS codes using the Schur square.
\begin{lemma}\label{lemmanongrs}
(1) \cite{couvreur2014} If $C$ is an $[n,k]$ GRS code with $\dim(C)\leq n/2$, then $\dim(C\star C)=2\dim(C)-1$.\\
(2) \cite{Mirandola2015} Let $C$ be an $[n,k]$ MDS code with $2\leq k\leq \frac{n-1}{2}$. Then $C$ is a GRS code if and only if $\dim(C\star C)=2\dim(C)-1$.   
\end{lemma}


The following lemma is a well known characterization of MDS codes in terms of generator matrices. 
\begin{lemma}\cite[p.319]{Macwilliams1977}\label{mdsnonsingular}
 Let $C$ be an $[n,k]$ code with a generator matrix $G$. Then $C$ is MDS if and only if all $k\times k$ sub-matrices of $G$ are non-singular.   
\end{lemma}

Let $\Lambda=\{\alpha_1,\alpha_2,\dots,\alpha_n\}\subseteq \mathbb{F}_q$. Let $M_{\Lambda}$ be a square Vandermonde matrix of order $n$ defined by 
$$M_{\Lambda}=\begin{bmatrix}
    1&1&\dots&1\\
    \alpha_1&\alpha_2&\dots&\alpha_n\\
    \vdots&\vdots&\vdots&\vdots\\
    \alpha_1^{n-2}&\alpha_2^{n-2}&\dots&\alpha_n^{n-2}\\
    \alpha_1^{n-1}&\alpha_2^{n-1}&\dots&\alpha_n^{n-1}
\end{bmatrix}.$$
It is well known that the determinant of $M_\Lambda$ is  $\det(M_{\Lambda})=\prod_{1\leq i< j\leq n}(\alpha_j-\alpha_i)=D(\alpha_1,\dots,\alpha_n)$. 
Now, we fix some notation that will be used throughout the paper. For an integer $1\leq t\leq n$, the $t^{\rm{th}}$ elementary symmetric function in $n$ variables is defined as
$$\sigma_t(x_1,x_2,\dots x_n)=\sum_{1\leq j_1<j_2<\dots<j_t\leq n}x_{j_1}x_{j_2}\cdots x_{j_t},$$
and we set  $\sigma_0(x_1,x_2,\dots,x_n)=1$, and $\sigma_t(x_1,x_2,\dots x_n)=0$ for all $t>n$ and $t<0$.

Let $S_t(x_1,x_2,\dots,x_n)$ be the complete symmetric polynomial of degree $t$ defined by 
$$S_t(x_1,x_2,\dots,x_n)=\sum_{t_1+t_2+\dots+t_n=t,\ t_i\geq 0}x_1^{t_1}x_2^{t_2}\dots x_n^{t_n}.$$ 
Let $\Lambda=\{\alpha_1,\alpha_2\dots,\alpha_n\}\subseteq \mathbb{F}_q$. By Cramer's rule \cite{cramer1750} , the solution of the system of linear equations 
$$\begin{bmatrix}
    1&1& \dots &1\\
    \alpha_1& \alpha_2& \dots&\alpha_n\\
    \alpha_1^2& \alpha_2^2& \dots&\alpha_n^2\\
    \vdots &\vdots &\dots&\vdots\\
    
    \alpha_1^{n-2}& \alpha_2^{n-2}& \dots&\alpha_n^{n-2}\\
    \alpha_1^{n-1}& \alpha_2^{n-1}& \dots&\alpha_n^{n-1}\\
\end{bmatrix}\begin{bmatrix}
    x_1\\
    x_2\\
    x_3\\
    \vdots\\
    x_{n-1}\\
      x_{n}\\
\end{bmatrix}=\begin{bmatrix}
    0\\
    0\\
    0\\
    \vdots\\
    0 \\
    1
\end{bmatrix}$$
is given by 
\begin{equation}\label{ui}
u_i=\prod_{1\leq j\leq n, j\neq i}(\alpha_i-\alpha_j)^{-1}, \ 1\leq i\leq n.
\end{equation}
 
 We denote $S_t(\alpha_1,\alpha_2,\dots,\alpha_n)$ by $S_t$ with $S_0=1$ and $\sigma_t(\alpha_1,\alpha_2,\dots,\alpha_n)$ by $\sigma_t$. For uniformity, we write $S_t=0$ for $t<0$. There is a fundamental relation between the elementary symmetric functions and the complete symmetric functions (for instance, see \cite[Page 21, Eq. ($2.6')$]{Macdonald1995})
\begin{equation}\label{eqA}
    \sum_{t=0}^N(-1)^{t}\sigma_tS_{N-t}=0, \ \ \  \text{for all } N\geq 1.
\end{equation}

\begin{lemma}\cite[Lemma 2.6]{Abdukhalikov2025nonrs}\label{paritylemma}
    Let $\Lambda=\{\alpha_1,\alpha_2,\dots,\alpha_n\}\subseteq \mathbb{F}_q$ and $u_i=\prod_{1\leq j\leq n, j\neq i}(\alpha_i-\alpha_j)^{-1}$ for $1\leq i\leq n$. Then 
$$\sum_{i=1}^nu_i\alpha_i^h=\begin{cases}
  0 &\text{ if } 0\leq h\leq n-2\\
  S_{h-n+1}(\alpha_1,\alpha_2,\dots,\alpha_n) &\text{ if }  h\geq n-1.
\end{cases}$$
\end{lemma} 
Throughout the paper, we fix $\Lambda=\{\alpha_1,\alpha_2,\dots,\alpha_n\}\subseteq \mathbb{F}_q$, $S_t=S_t(\alpha_1,\alpha_2,\dots,\alpha_n)$, $\sigma_t=\sigma_t(\alpha_1,\alpha_2,\dots,\alpha_n)$, $u_i$'s as in Eq. \eqref{ui}, $D(\alpha_1,\alpha_2,\dots,\alpha_n)=\det(M_{\Lambda})$ unless specified otherwise.

For a given partition $\lambda=(\lambda_1,\lambda_2, \dots, \lambda_n)$ with $\lambda_1\geq \lambda_2\geq \dots\geq \lambda_n$, the Schur function at $(\alpha_1,\dots,\alpha_n)$ is defined as (for instance, see \cite[Section 3]{Marchi2001})
\begin{equation}\label{schur-eq}
s_\lambda(\alpha_1,\dots,\alpha_n)=\frac{\det(A_{\lambda+\delta}(\Lambda))}{\det (A_\delta(\Lambda))}, 
\end{equation}
where $\delta=(n-1,n-2,\dots,1,0)$, and 
$$A_{\gamma}(\Lambda)=\begin{bmatrix}
  \alpha_1^{\gamma_1}&\alpha_2^{\gamma_1}&\dots&\alpha_n^{\gamma_1}\\  
   \alpha_1^{\gamma_2}&\alpha_2^{\gamma_2} &\dots&\alpha_n^{\gamma_2}\\  
   \vdots &\vdots&\vdots&\vdots\\
    \alpha_1^{\gamma_n}&\alpha_2^{\gamma_n}&\dots&\alpha_n^{\gamma_n}\\  
\end{bmatrix}$$
for a partition $\gamma=(\gamma_1,\gamma_2,\dots,\gamma_n)$ with $\gamma_1\geq \gamma_2\geq \dots\geq \gamma_n$.

A diagram for a given partition $\lambda=(\lambda_1,\lambda_2, \dots, \lambda_n)$ with $\lambda_1\geq \lambda_2\geq \dots\geq \lambda_n$ is defined as the set of points $(i,j)\in \mathbb{Z}^2$ such that $1\leq j\leq \lambda_i$. For example, let $\lambda=(6,4,3,3,1)$, diagram is
\begin{align*}
    &\bullet \hspace{1 cm} \bullet \hspace{1 cm}    \bullet  \hspace{1 cm} \bullet \hspace{1 cm}  \bullet \hspace{1 cm} \bullet \\
       &\bullet \hspace{1 cm} \bullet \hspace{1 cm}    \bullet  \hspace{1 cm} \bullet \hspace{1 cm} \\
       & \bullet \hspace{1 cm} \bullet \hspace{1 cm}    \bullet  \hspace{1 cm}  \\
        &\bullet \hspace{1 cm} \bullet \hspace{1 cm}    \bullet \\
        &\bullet
\end{align*}
It is often convenient to represent the nodes $(i,j)$ as squares, in which case the diagram becomes

$$\begin{tikzpicture}[scale=0.8]
\foreach \x in {0,...,5}
    \draw (\x,0) rectangle (\x+1,1);

\foreach \x in {0,...,3}
    \draw (\x,-1) rectangle (\x+1,0);

\foreach \x in {0,...,2}
    \draw (\x,-2) rectangle (\x+1,-1);
    
\foreach \x in {0,...,2}
    \draw (\x,-3) rectangle (\x+1,-1);   

\draw (0,-4) rectangle (1,-2);

\end{tikzpicture}.$$

The conjugate of a partition $\lambda$ is $\lambda'$ whose diagram is the transpose of the diagram $\lambda$, that is,  the diagram obtained by reflection in the
main diagonal. We denote the conjugate of a partition $\lambda$ by $\lambda'$ throughout the paper.  For example, the conjugate partition of $\lambda=(6,4,3,3,1)$ is $\lambda'=(5,4,4,2,1,1)$. For a given partition  $\lambda=(\lambda_1,\lambda_2, \dots, \lambda_n)$ with $\lambda_1\geq \lambda_2\geq \dots\geq \lambda_n$, the first Jacobi-Trudi identity \cite{Macdonald1995} is  
\begin{align}\label{first-jacobi}
   s_{\lambda}(\alpha_1,\alpha_2,\dots,\alpha_n)=&\det(S_{\lambda_i-i+j})_{1\leq i,j\leq n},
\end{align}
where $S_t=S_t(\alpha_1,\alpha_2,\dots,\alpha_n)$, and the second Jacobi-Trudi identity \cite{Macdonald1995} is
\begin{align}\label{second-jacobi}
   s_{\lambda}(\alpha_1,\alpha_2,\dots,\alpha_n)=&\det(\sigma_{\lambda_i'-i+j})_{1\leq i,j\leq \lambda_1},
\end{align}
where 
$\lambda'$ is the conjugate partition of $\lambda$ and $\sigma_t=\sigma_t(\alpha_1,\alpha_2,\dots,\alpha_n)$.

\section{A family of codes $C(I)$}\label{firstfam}

Let $I=\{m_1,m_2,\dots,m_k\}\subseteq \{q-2,\dots,1,0\}$ with $m_1> m_2> \dots> m_k=0$, $k\ge 3$ and $\Lambda=\{\alpha_1,\alpha_2,\dots,\alpha_n\}\subseteq \mathbb{F}_q$ with $n>m_1$. Let $\bar{I}=\{0,1,2,\dots,m_1\}\setminus \{m_k,m_{k-1},\dots,m_2,m_1\}$. Define a matrix $G(I)$ as follows 
\begin{align*}
     G(I)=\begin{bmatrix}
    \alpha_1^{m_k}&\alpha_2^{m_k} & \dots&\alpha_n^{m_k}\\
    \alpha_1^{m_{k-1}}&\alpha_2^{m_{k-1}} & \dots&\alpha_n^{m_{k-1}}\\
    \vdots&\vdots&\vdots&\vdots\\
    \alpha_1^{m_2}&\alpha_2^{m_2} & \dots&\alpha_n^{m_2}\\
    \alpha_1^{m_1}&\alpha_2^{m_1} & \dots&\alpha_n^{m_1}\\
\end{bmatrix}_{k\times n}.
\end{align*}
Note that matrix $G(I)$ can be obtained by deleting rows corresponding to exponents in $\bar{I}$ from the generator matrix of $RS( n, m_1+1,\Lambda)$. We denote $C(I)$ as the linear code generated by $G(I)$. 
\begin{proposition}
    Linear code $C(I)$ has parameters $[n,k,d]$ with $n-m_1\leq d\leq n-k+1$.
\end{proposition}
\begin{proof}
   It is easy to see that $C(I)$ is an $[n,k]$ code. Note that $C(I)$ is a subcode of $RS(n,m_1+1,\Lambda)$. Therefore, $d(C(I))\geq d(RS(n,m_1+1,\Lambda))=n-(m_1+1)+1=n-m_1$. By the Singleton bound, we have  $d(C(I)) \leq n-k+1$.
\end{proof}

\subsection{Parity check matrix for code $C(I)$ }
In this subsection, we determine a parity check matrix for code $C(I)$. For $1\leq l\leq n$, define 
\begin{align}\label{Gamma}
    \Gamma_{i,l}=&\sum_{t=0}^{m_1-i}(-1)^{t}\sigma_t \alpha_l^{n-i-t-1}\\
    =& \alpha_l^{n-i-1}-\sigma_1\alpha_l^{n-i-2}+\dots+ (-1)^{m_1-i}\sigma_{m_1-i}\alpha_l^{n-m_1-1}.
\end{align}

\begin{lemma}\label{lemma-ij-parity}
Let $R_{i}=(u_1\Gamma_{i,1},u_2\Gamma_{i,2},\dots,u_n\Gamma_{i,n})$  for $i\in \bar{I}$, where $u_i$'s are as in Eq. \eqref{ui}, and  
   $\Lambda^s=(\alpha_1^s,\alpha_2^s,\dots,\alpha_n^s)$. Then, for  $0\leq s\leq m_1$, we have  
   \begin{align*}
      R_{i}\cdot \Lambda^s= 
   \begin{cases}
     0 & \text{ if }   s\neq i,\\
     1 &  \text{ if } s=i.
   \end{cases}
   \end{align*} 
\end{lemma}
\begin{proof}
We have
\begin{align*}
      R_{i}\cdot \Lambda^s=& \sum_{l=1}^n u_l\Gamma_{i,l}\alpha_l^s\\
      =& \sum_{l=1}^n u_l \left (  \sum_{t=0}^{m_1-i}(-1)^{t}\sigma_t \alpha_l^{n-i-t-1}  \right )\alpha_l^s\\
      =& \sum_{l=1}^n \left (  \sum_{t=0}^{m_1-i}(-1)^{t}\sigma_t u_l\alpha_l^{n-i-t-1+s}  \right )\\
      =&  \sum_{t=0}^{m_1-i} (-1)^t \sigma_t \left (  \sum_{l=1}^n u_l\alpha_l^{n-i-t-1+s}  \right ). 
\end{align*}
Then, by Lemma \ref{paritylemma}, 
 $$R_{i}\cdot \Lambda^s  = \sum_{t=0}^{m_1-i} (-1)^t \sigma_t S_{(n-i-t-1+s)-(n-1)}\\
   = \sum_{t=0}^{m_1-i} (-1)^t \sigma_t S_{s-i-t}.$$
If $s<i$, then $s-i-t<0$ and $R_{i}\cdot \Lambda^s =0$. If $s\ge i$ then 
\begin{align*}   
   \hspace{2 cm } R_{i}\cdot \Lambda^s  
   =& \sum_{t=0}^{s-i} (-1)^t \sigma_t S_{(s-i)-t}+ \sum_{t=s-i+1}^{m_1-i} (-1)^t \sigma_t S_{(s-i)-t}\\
   =& \sum_{t=0}^{s-i} (-1)^t \sigma_t S_{(s-i)-t}+ 0, 
\end{align*}

since $(s-i)-t<0\ \ 
\forall t\geq (s-i)+1$.    
Thus, by Eq. \eqref{eqA},
\begin{align*}
   R_{i}\cdot \Lambda^s=\begin{cases}
       0 \text{ if } s\neq i\\
       1 \text{ if } s=i.
   \end{cases} 
\end{align*}
This finishes the proof. 
\end{proof}

\begin{theorem}\label{parity-ci}
Let $u_i$'s be as in Eq. \eqref{ui}. Denote $R_{i}=(u_1\Gamma_{i,1},u_2\Gamma_{i,2},\dots,u_n\Gamma_{i,n})$, $h_l=(u_1\alpha_1^l,u_2\alpha_2^l,\dots,u_n\alpha_n^l)$, and  $\Lambda^s=(\alpha_1^s,\alpha_2^s,\dots,\alpha_n^s)$. Define a matrix $H(I)$ of order $(n-k)\times n$ whose rows are \begin{align*}
     \{h_0,h_1,h_2,\dots,h_{n-m_1-2}\}\cup \{R_{i}:\ i\in \bar{I}\},
 \end{align*}
that is,
    $$H(I)=\begin{bmatrix}
         u_1&u_2&\dots&u_n\\
u_1\alpha_1&u_2\alpha_2&\dots&u_n\alpha_n\\
u_1\alpha_1^2&u_2\alpha_2^2&\dots&u_n\alpha_n^2\\
\vdots&\vdots&\vdots&\vdots\\
u_1\alpha_1^{n-m_1-2}&u_2\alpha_2^{n-m_1-2}&\dots&u_n\alpha_n^{n-m_1-2}\\
u_1\Gamma_{i,1}&u_2\Gamma_{i,2}&\dots&u_n\Gamma_{i,n} : i\in \bar{I}\\
    \end{bmatrix}_{(n-k)\times n}.$$
  Then $H(I)$ is a parity check matrix for $C(I)$.
\end{theorem}
\begin{proof}
Note that the first $(n-m_1-1)$ rows of $H(I)$ are orthogonal to each row of $G(I)(\Lambda)$ (by Lemma \ref{paritylemma}). Also, the remaining $(m_1+1-k)$ rows of $H(I)$ are orthogonal to each row of $G(I)$ (by Lemma \ref{lemma-ij-parity}). It is sufficient to show that the rows of $H(I)$ are linearly independent.  
Note that 
for $0\leq l\leq n-m_1-2$ and $0\leq s\leq m_1$, 
\begin{align*}
    \Lambda^s \cdot h_l=\sum_{t=1}^nu_t\alpha_t^{l+s}=0
\end{align*}
by Lemma \ref{paritylemma}, since $l+s\leq n-2$.
Now, we show that the rows of $H(I)$ are linearly independent. Let $\bar{I}=\{i_1,i_2,\dots,i_{m_1+1-k}\}$ (as $|\bar{I}|=m_1+1-k$).
Suppose that there exist scalars $a_0,a_1,\dots,a_{n-m_1-2},b_1,b_2, \dots,b_{m_1+1-k}$   such that 
\begin{align*}
    a_0h_0+a_1h_1+\dots+a_{n-m_1-2}h_{n-m_1-2}+b_1R_{i_1}+b_2R_{i_2}+\dots+b_{m_1+1-k}R_{i_{m_1+1-k}}=0.
\end{align*}
Then, using Lemma \ref{lemma-ij-parity}, we have \begin{align*}
    &\Lambda^{i_{1}}\cdot (a_0h_0+a_1h_1+\dots+a_{n-m_1-2}h_{n-m_1-2} +b_1R_{i_1}+b_2R_{i_2}+\dots+b_{m_1+1-k}R_{i_{m_1+1-k}})=0\\
    & \implies  b_{1}=0,
\end{align*}
and \begin{align*}
    &\Lambda^{i_{2}}\cdot (a_0h_0+a_1h_1+\dots+a_{n-m_1-2}h_{n-m_1-2}+b_1R_{i_1}+b_2R_{i_2}+\dots+b_{m_1+1-k}R_{i_{m_1+1-k}})=0\\
    & \implies  b_{2}=0,
\end{align*}
and so on. We get $b_1=b_2=\dots=b_{m_1+1-k}=0$.
Therefore,  $a_0h_0+a_1h_1+\dots+a_{n-m_1-2}h_{n-m_1-2}=0$. It is easy to see that rows $h_0,h_1,\dots,h_{n-m_1-2}$ are linearly independent. Hence $a_0=a_1=\dots=a_{n-m_1-2}=0$. Thus, the rows of $H(I)$ are linearly independent. 
\end{proof}


\section{MDS and non-GRS properties of code $C(I)$ }\label{sec-mds-nongrs}

In this section, we investigate when the code $C(I)$ is MDS and when it is not equivalent to a GRS code.

\subsection{MDS properties of code $C(I)$ }

\begin{theorem}\label{thm-MDs}
   The code  $C(I)$ is MDS if and only if the Schur function
\begin{align*}
    s_{m-\delta}(\beta_1,\beta_2,\dots,\beta_k)\neq 0
\end{align*}
for all $k$-subsets $\{\beta_1, \beta_2, \dots,\beta_k\}\subseteq \Lambda$, where $m=(m_1,m_2,\dots,m_k)$ and $\delta=(k-1,k-2,\dots,1,0)$.
\end{theorem}
\begin{proof}
Denote the elements of $I$ as $m=(m_1,m_2,\dots,m_k)$ a tuple. We show that any $k\times k$ submatrix of $G(I)$  is invertible.  Without loss of generality, let
 \begin{align*}
A'_m(\beta)=\begin{bmatrix}
    \beta_1^{m_k}&\beta_2^{m_k} & \dots&\beta_k^{m_k}\\
    \beta_1^{m_{k-1}}&\beta_2^{m_{k-1}} & \dots&\beta_k^{m_{k-1}}\\
    \vdots&\vdots&\vdots&\vdots\\
    \beta_1^{m_2}&\beta_2^{m_2} & \dots&\beta_k^{m_2}\\
    \beta_1^{m_1}&\beta_2^{m_1} & \dots&\beta_k^{m_1}\\
\end{bmatrix}_{k\times k}   
 \end{align*}
be  a $k\times k$ submatrix of $G(I)$  for some  $\beta=\{\beta_1,\beta_2,\dots,\beta_k\}\subseteq \Lambda$. 
The matrix $A'_m(\beta)$ is obtained from the matrix $A_m(\beta)$ by reversing the order of rows, thus $\det (A'_{m}(\beta))= (-1)^{k(k-1)/2}\det (A_{m}(\beta))$.  
Let  $\delta=(k-1,k-2,\dots,1,0)$. Then $A'_\delta(\beta)$ is simply a Vandermonde matrix. By Eq. \eqref{schur-eq}, we have 
\begin{equation*}
\frac{\det(A'_{m}(\beta))}{\det (A'_\delta(\beta))}=\frac{\det(A_{m}(\beta))}{\det (A_\delta(\beta))}=
s_{m-\delta}(\beta_1,\beta_2,\dots,\beta_k), 
\end{equation*}
that is, 
$$\det (A'_{m}(\beta))=\det (A'_\delta(\beta))\cdot s_{m-\delta}(\beta_1,\beta_2,\dots,\beta_k)=\left (\prod_{1\leq i<j\leq k}(\beta_j-\beta_i)\right )\cdot s_{m-\delta}(\beta_1,\beta_2,\dots,\beta_k).$$
Hence, $A'_m(\beta)$  is non-singular if and only if $s_{m-\delta}(\beta_1,\beta_2,\dots,\beta_k)\neq 0$. The rest follows from Lemma \ref{mdsnonsingular}.
\end{proof}


Note that if $I=\{k-1,k-2,k-3,\dots,1,0\}$, then $C(I)$ is the standard $RS(n,k,\Lambda)$ code. Next, we show that Theorem \ref{thm-MDs} generalizes several known results. 

\begin{corollary}
\cite{Jin2024} Let $I=\{k,k-1,\dots,i+1,i-1,\dots,1,0\}$ for $1\leq i\leq k-1$, that is, $\bar{I}= \{i\}$.  
Then $C(I)$ is MDS if and only if 
$$\sigma_{k-i}(\beta_1,\beta_2,\dots,\beta_k)\neq 0$$ 
for all $k$-subsets $\{\beta_1,\beta_2, \dots,\beta_k\}\subseteq \Lambda$.  
\end{corollary}
\begin{proof}
Observe that    
\begin{align*}
        m=&(k,k-1,\dots,i+1,i-1,\dots,1,0)\\
        \delta=&(k-1,k-2,\dots,1,0)\\
        (m-\delta)=&(\underbrace{1,1,\dots,1}_{(k-i)-times},0,\dots,0)\\
        (m-\delta)'=& (k-i,0,0,\dots,0).
\end{align*}
By Theorem \ref{thm-MDs}, $C(I)$ is MDS if and only if $s_{m-\delta}(\beta_1,\beta_2,\dots,\beta_k)\neq 0$ for all $\{\beta_1,\beta_2,\dots,\beta_k\}\subseteq \Lambda$.    
 Denote $\sigma_t=\sigma_t(\beta_1,\beta_2,\dots,\beta_k)$.  By the second Jacobi-Trudi identity \eqref{second-jacobi},
 \begin{align*}
 s_{(m-\delta)}(\beta_1,\beta_2,\dots,\beta_k)=&\det(\sigma_{(m-\delta)_i'-i+j})_{1\leq i,j\leq k}\\
 =& \begin{vmatrix}
     \sigma_{k-i} & \sigma_{k-i+1} &\dots & \sigma_{k-i+k-1} \\
     \sigma_{-1} & \sigma_{0} &\dots & \sigma_{k-2}  \\
     \sigma_{-2} & \sigma_{-1} &\dots & \sigma_{k-3}  \\
     \vdots &\vdots &\vdots &\\
     \sigma_{-k+1} & \sigma_{-k+2} &\dots &  \sigma_{0}   
 \end{vmatrix}=\sigma_{k-i}.    
 \end{align*}
 This completes the proof. 
\end{proof}

\begin{corollary}
\cite{abdukhalikov2026} Let $I=\{k+1,k,\dots, j+1,j-1,\dots i+1,i-1,\dots,1,0\}$ for $1\leq i<j\leq k$, 
that is, $\bar{I}= \{j, i\}$. 
Then $C(I)$ is MDS if and only if 
$$\sigma_{k-i}(\beta_1,\dots,\beta_k)\sigma_{k-j+1}(\beta_1,\dots,\beta_k)-\sigma_{k-j}(\beta_1,\dots,\beta_k)\sigma_{k-i+1}(\beta_1,\dots,\beta_k)\neq 0$$
for all $k$-subsets $\{\beta_1,\beta_2, \dots,\beta_k\}\subseteq \Lambda$.  
\end{corollary}
\begin{proof}
Note that    \begin{align*}
        m=&(k+1,k,\dots,j+1,j-1,\dots,i+1,i-1,\dots,1,0)\\
        \delta=&(k-1,k-2,\dots, j-1,j-2,\dots, i,i-1,\dots, 1,0)\\
        (m-\delta)=&(\underbrace{2,2,\dots,2}_{(k-j+1)-times},\underbrace{1,1,\dots,1}_{j-i-1-times},\underbrace{0,0,\dots,0}_{i-times})\\
        (m-\delta)'=& (k-i,k-j+1,0,\dots,0).
    \end{align*}
By Theorem \ref{thm-MDs}, $C(I)$ is MDS if and only if $s_{m-\delta}(\beta_1,\beta_2,\dots,\beta_k)\neq 0$ for all $k$-subsets $\{\beta_1,\beta_2, \dots,\beta_k\}\subseteq \Lambda$.    
Denote $\sigma_t=\sigma_t(\beta_1,\beta_2,\dots,\beta_k)$. By the second Jacobi-Trudi identity \eqref{second-jacobi},
 \begin{align*}
 s_{(m-\delta)}(\beta_1,\beta_2,\dots,\beta_k)=&\det(\sigma_{(m-\delta)_i'-i+j})_{1\leq i,j\leq k}\\
 =&\begin{vmatrix}
     \sigma_{k-i} & \sigma_{k-i+1} &\dots & \sigma_{k-i+k-1} \\
     \sigma_{k-j} & \sigma_{k-j+1} &\dots & \sigma_{k-j+k-1} \\
     \sigma_{-2} & \sigma_{-1} &\dots & \sigma_{k-3}  \\
     \vdots &\vdots &\vdots &\\
     \sigma_{-k+1} & \sigma_{-k+2} &\dots &  \sigma_{0}   
 \end{vmatrix}\\
 =& \begin{vmatrix}
     \sigma_{k-i} & \sigma_{k-i+1}\\
     \sigma_{k-j} & \sigma_{k-j+1}
 \end{vmatrix} \\
 =&\sigma_{k-i}\sigma_{k-j+1}-\sigma_{k-j}\sigma_{k-i+1}.    
 \end{align*}
 This completes the proof.
\end{proof}

\begin{corollary}
Let $\bar{I}=\{i_1,i_2,\dots,i_r\}$ with $i_1<i_2<\dots<i_r$, that is, $I=\{0,1,2,\dots,k+r-1\}\setminus \bar{I}$. 
Then $C(I)$ is MDS if and only if     
$$
\begin{vmatrix}
     \sigma_{k-i_1} & \sigma_{k-i_1+1} &\dots & \sigma_{k-i_1+r-1} \\
     \sigma_{k-i_2} & \sigma_{k-i_2+1} &\dots & \sigma_{k-i_2+r-1}  \\
          \vdots &\vdots &\vdots &\\
     \sigma_{k-i_r} & \sigma_{k-i_r+1} &\dots &  \sigma_{k-i_r+r-1}   
\end{vmatrix}
\neq 0
$$
for all $k$-subsets $\{\beta_1,\beta_2, \dots,\beta_k\}\subseteq \Lambda$.   
\end{corollary}
\begin{proof}
Let \(m=(m_1,\ldots,m_k)\) lists the elements of \(I\) in decreasing order, and 
\[I=\{0,1,\ldots,k+r-1\}\setminus\{i_1,\ldots,i_r\},\qquad i_1<i_2<\cdots<i_r. \]
Let
\[\lambda=m-\delta,\qquad \delta=(k-1,k-2,\ldots,0).\]
Since exactly \(k-a\) elements of \(I\) are smaller than \(m_a\), $1\le a\le k$, we  have
\[ \lambda_a=m_a-(k-a)
=\#\{i_j \mid i_j<m_a\}. \]
Thus, \(\lambda_a\) counts the deleted exponents smaller than \(m_a\).

By definition,
\[ \lambda'_j=\#\{a \mid \lambda_a\ge j\}=\#\{a \mid m_a>i_j\}.\]
There are exactly \(k+r-1-i_j\) integers greater than \(i_j\) in \(\{0,\ldots,k+r-1\}\). Among them, exactly \(r-j\) are deleted, namely \(i_{j+1},\ldots,i_r\). 
Consequently,
\[\lambda'_j=(k+r-1-i_j)-(r-j)=k-i_j+j-1.\]
Since \(\lambda_1=r\), by the second Jacobi–Trudi identity \eqref{second-jacobi} we obtain
\[s_{m-\delta}(\beta_1,\beta_2,\dots,\beta_k)
=\det\left(\sigma_{\lambda'_a-a+b}\right)_{1\le a,b\le r}\\
=\det\left(\sigma_{k-i_a+b-1}\right)_{1\le a,b\le r}.\]
This completes the proof. 
\end{proof}

\begin{corollary}
\cite{abdukhalikov2026} Let $I=\{h,k-2,k-3,\dots,1,0\}$. Then $C(I)$ is MDS if and only if
$$S_{h-k+1}(\beta_1,\beta_2,\dots,\beta_k)\neq 0$$ 
     for all  $k$-subsets $\{\beta_1,\beta_2, \dots,\beta_k\}\subseteq \Lambda$.
\end{corollary}
\begin{proof}
Observe that
 \begin{align*}
    m=&(h,k-2,k-3,\dots,1,0)\\
    \delta=&(k-1,k-2,\dots,1,0)\\
    m-\delta=&(h-k+1,0,0,\dots,0).
 \end{align*}
By Theorem \ref{thm-MDs}, $C(I)$ is MDS if and only if $s_{m-\delta}(\beta_1,\beta_2,\dots,\beta_k)\neq 0$ for all $k$-subsets $\{\beta_1,\beta_2,\dots, \beta_k\}\subseteq \Lambda$.    
 Denote $S_t=S_t(\beta_1,\beta_2,\dots,\beta_k)$. By the first Jacobi-Trudi identity \eqref{first-jacobi},
 \begin{align*}
 s_{(m-\delta)}(\beta_1,\beta_2,\dots,\beta_k)
 =&      \det(S_{(m_i-\delta_i)-i+j} )_{1\leq i,j\leq k} \\
 =& \begin{vmatrix}
           S_{h-k+1} &S_{h-k+2}&S_{h-k+3}&\dots&S_{h-k+k}\\
           S_{-1} & S_0 &S_1&\dots & S_{k-2}\\
           S_{-2}& S_{-1} & S_0 &\dots & S_{k-3}\\
           \vdots & \vdots & \vdots  & \vdots &\vdots\\
           0 & 0& 0& \dots& S_0
\end{vmatrix} \\
=&S_{h-k+1}(\beta_1,\beta_2,\dots,\beta_k).
    \end{align*}
This completes the proof.   
\end{proof}

In \cite{Abdukhalikov2025nonrs}, 
some generic examples of non-GRS MDS codes are presented with length up to $(q/p) + 1$.


\subsection{Non-GRS property of code $C(I)$}

Note that $I=\{m_1,m_2,\dots,m_k=0\}\subseteq \{q-2,\dots,1,0\}$  implies that $\dim (C)= |I|=k$. 



 \begin{theorem}\cite[Theorem 1.2]{nathanson1996}
 \label{theorem-cardA}
     Let $A$ be a set of integers. Then $|A+A|\geq 2|A|-1$.
Moreover, if $A$ is a set of integers with $|A + A| = 2|A|- 1$, then
$A$ is an arithmetic progression.
 \end{theorem}


\begin{theorem}
\label{nonarithm}
Let $k\leq \frac{n}{2}$, $m_1 < \frac{n}{2}$. If $C(I)$ is an MDS code and $I$ is not an arithmetic progression, then  $C(I)$ is a non-GRS MDS code. 
\end{theorem}

\begin{proof}
Let $P_{\Lambda}= \prod_{\lambda\in\Lambda}(x-\lambda)$. 
The dimension of the Schur square of $C(I)$ is given by $\dim \text{span} \{ x^s \bmod{P_{\Lambda}(x)} \mid s \in I+I\}=|I+I|$. 
Then our statement follows from Theorem \ref{theorem-cardA} and Lemma \ref{lemmanongrs}. 
\end{proof}

\begin{corollary}
Let $k\ge 4$, $n\ge 2k+3$, $|\bar{I}|=2$. If $C(I)$ is an MDS code, then  $C(I)$ is a non-GRS MDS code.     
\end{corollary}

\begin{proof}
If $|\bar{I}|=2$ then $m_1=k+1$. 
If $I$ is a $k$-term arithmetic progression, its step should be equal to $(k+1)/(k-1)=1+(2/(k-1))$, a contradiction. Thus, $C(I)$ is a non-GRS MDS code by Theorem \ref{nonarithm}.  
\end{proof}

\begin{remark}
An analog of Theorem  \ref{theorem-cardA} is not true if $A$ is a subset of abelian group $\mathbb{Z}_{q-1}$. Indeed, consider $q=7$, $A=\{0,1,3\}$. Then $A+A=\{0,1,2,3,4\}$ consists of $2\cdot3-1=5$ elements, but $A$ is not an  arithmetic progression. 
\end{remark}

\begin{example}
Let $q=2^d\ge 8$, $n=2^d$, $\Lambda = {\mathbb F}_q$, $k=4$. Then for $\gcd(e,d)=1$, the set $I_e=\{0,1,2^e,2^e+1\}$ generates MDS code $C_e$ \cite{Casse1982}. Its extension to a code of length $q+1$ corresponds to Segre arcs. If $2\leq e \leq d-2$ and $\gcd(e,d)=1$, then $C_e$ is a non-GRS code by Theorem \ref{nonarithm}.  
\end{example}

Below we provide some examples, verified by MAGMA \cite{magma}. 
\begin{example}\label{q17}
    Let $q=17$, $n=10$, and $\Lambda =\{1,2,4,5,6,11,12,13,15,16\}$. 
    For $I=\{0, 1, 7\}$, the code $C(I)$ is a non-GRS MDS $[10,3,8]_{17}$.
\end{example}

\begin{example}\label{q17-2}
    Let $q=17$, $n=9$, and $\Lambda =\{0,3,5,6,7,10,11,12,14\}= \{0\}\cup \{\text{nonsquares in} \ {\mathbb F}_q\}$. 
    For $I=\{0, 1, 6\}$, $\{0, 2, 3\}$, $\{0, 2, 7\}$ and $\{0, 5, 6\}$, the code $C(I)$ is a non-GRS MDS $[9,3,7]_{17}$.
\end{example}

\begin{example}\label{q17-3}
    Let $q=17$, $n=11$, and $\Lambda=\{0,1,2,3,5,6,11,12,14,15,16\}$. For $I=\{0, 1, 10\}$, the code $C(I)$ is a non-GRS MDS $[11,3,9]_{17}$ code. 
\end{example}

\begin{example}
    Let $q=23$, $n=12$, and $\Lambda =\{0,5,7,10,11,14,15,17,19,20,21,22\}= \{0\}\cup \{\text{nonsquares in} \ {\mathbb F}_q\}$. 
    For $I=\{0, 1, 3, 5\}$, $\{0, 1, 5, 9\}$, $\{0, 2, 6, 10\}$, $\{0, 2, 7, 8\}$, $\{0, 2, 7, 10\}$, $\{0, 3, 4, 5\}$, $\{0, 3, 4, 9\}$, $\{0, 6, 7, 8\}$ or $\{0, 6, 8, 10\}$, the code $C(I)$ is a non-GRS MDS $[12,4,9]_{23}$ code. 
\end{example}


\begin{example}
    Let $q=27$, $n=14$, and $\Lambda = \{0\}\cup \{\text{nonsquares in} \ {\mathbb F}_q\}$. 
    For $I=\{0, 1, 12\}$, the code $C(I)$ is a non-GRS MDS $[14,3,12]_{27}$. 
\end{example}

\begin{example}
    Let $q=27$, $n=14$, and $\Lambda = \{0\}\cup \{\text{nonsquares in} \ {\mathbb F}_q\}$. 
    For $I=\{0,1,5,8,12\}$, the code $C(I)$ is a non-GRS MDS $[14,5,10]_{27}$. 
\end{example}

As the dual of a non-GRS MDS code is also a non-GRS MDS code, the duals of the above codes yield non-GRS MDS codes with parameters $[10, 7,4]_{17}$, $[9,6,4]_{17}$, $[11,8,4]_{17}$, $[12,8,5]_{23}$, $[14,11,4]_{27}$, $[14,9,6]_{27}$, and $[q,q-4, 5 ]_q$ for $q=2^d$, $2\leq e \leq d-2$, $\gcd(e,d)=1$.

\begin{example}
Table \ref{MDS codes} shows some possible sets $I$  for $\Lambda={\mathbb F}_q$ , $7\le q\le 16$ and $4\le k \le 8$, such that code $C(I)$ is MDS. 
All the codes are equivalent to GRS codes, except when $k=5$, $q=8$. In this exceptional case the codes corresponding to $I=\{0,1,2,3,4\}$, $\{0,1,2,4,5\}$,   $\{0,1,2,4,6\}$, $\{0,1,3,5,6\}$, $\{0,2,3,5,6\}$ and  $\{0,3,4,5,6\}$ are GRS codes, whereas those corresponding to $I=\{0,1,3,4,6\}$, $\{0,1,2,5,6\}$,  $\{0,2,3,4,5\}$ are non-GRS codes. The duals of these codes have dimension $3$. Recall that, for $q=8$, there are exactly two projective-equivalence classes of ovals \cite{abdukhalikov2021,abdukhalikov2024}. These two classes give rise, respectively, to GRS and non-GRS codes.  
\end{example}

\begin{table}
    \centering
\scriptsize
\begin{tabular}{|c|c|c|c|c|c|c|}
    \hline 
      & $q=7$  & $q=8$ & $q=9$ & $q=11$ & $q=13$ & $q=16$ \\
    \hline
    $k=4$ & 
    \makecell{(0,1,2,3) \\ (0,3,4,5)} & 
    \makecell{(0,1,2,3) \\ (0,1,3,5) \\ (0,1,4,5) \\ (0,2,3,6) \\ (0,2,4,6) \\ (0,4,5,6)} & 
    \makecell{(0,1,2,3) \\ (0,1,3,6) \\ (0,2,5,7) \\ (0,5,6,7)} & 
    \makecell{(0,1,2,3) \\ (0,1,4,7) \\ (0,3,6,9) \\ (0,7,8,9)} & 
    \makecell{(0,1,2,3) \\ (0,2,7,9) \\ (0,3,5,10) \\ (0,9,10,11)} & 
    \makecell{(0,1,2,3) \\ (0,2,4,6) \\ (0,1,8,9) \\ (0,3,7,11) \\ (0,4,8,12) \\ (0,9,11,13) \\ (0,6,7,14) \\ (0,12,13,14)}\\
    \hline
    $k=5$ & 
    \makecell{(0,1,2,3,4) \\ (0,2,3,4,5)} & 
    \makecell{(0,1,2,3,4) \\ (0,1,2,4,5) \\ (0,2,3,4,5) \\ (0,1,2,4,6) \\ (0,1,3,4,6) \\ (0,1,2,5,6) \\ (0,1,3,5,6) \\ (0,2,3,5,6) \\ (0,3,4,5,6)} & 
    \makecell{(0,1,2,3,4) \\ (0,1,3,4,6) \\ (0,2,4,5,7) \\ (0,4,5,6,7)} & 
    \makecell{(0,1,2,3,4) \\ (0,1,4,7,8) \\ (0,2,3,6,9) \\ (0,6,7,8,9)} & 
    \makecell{(0,1,2,3,4) \\ (0,2,4,7,9) \\ (0,3,5,8,10) \\ (0,8,9,10,11)} & 
    \makecell{(0,1,2,3,4) \\ (0,2,4,6,8) \\ (0,1,2,8,9) \\ (0,1,4,8,12) \\ (0,7,9,11,13) \\ (0,3,7,11,14 ) \\ (0,6,7,13,14) \\ (0,11,12,13,14)}\\   
    \hline
    $k=6$ & 
    (0,1,2,3,4,5) & 
    \makecell{(0,1,2,3,4,5) \\ (0,1,2,3,4,6) \\ (0,1,2,3,5,6) \\ (0,1,2,4,5,6) \\ (0,1,3,4,5,6) \\ (0,2,3,4,5,6)} & 
    \makecell{(0,1,2,3,4,5) \\ (0,1,2,4,5,7) \\ (0,1,3,4,6,7) \\ (0,3,4,5,6,7)} & 
    \makecell{(0,1,2,3,4,5) \\ (0,1,4,5,7,8) \\ (0,2,3,5,6,9) \\ (0,5,6,7,8,9)} & 
    \makecell{(0,1,2,3,4,5) \\ (0,1,3,5,8,10) \\ (0,2,4,7,9,11) \\ (0,7,8,9,10,11 )} & 
    \makecell{( 0,1,2,3,4,5) \\ (0,2,4,6,8,10) \\ (0,1,2,8,9,10) \\ (0,1,4,5,8,12) \\ (0,5,7,9,11,13) \\ (0,3,7,10,11,14) \\ (0,5,6,7,13,14) \\ (0,10,11,12,13,14) }\\   
    \hline
    $k=7$ &  & (0,1,2,3,4,5,6) & 
    \makecell{(0,1,2,3,4,5,6) \\ (0,1,2,3,4,6,7) \\ (0,1,2,4,5,6,7) \\ (0,2,3,4,5,6,7)} & 
    \makecell{(0,1,2,3,4,5,6) \\ (0,1,2,4,5,7,8) \\ (0,2,3,5,6,8,9) \\ (0,4,5,6,7,8,9)} & 
    \makecell{(0,1,2,3,4,5,6) \\ (0,1,3,5,6,8,10)  \\ (0,2,4,6,7,9,11) \\ (0,6,7,8,9,10,11)} & 
    \makecell{(0,1,2,3,4,5,6) \\ (0,1,2,3,8,9,10)  \\ (0,1,4,5,8,9,12)\\
    (0,2,4,6,8,10,12)\\
    (0,3,5,7,9,11,13)\\
    (0,3,6,7,10,11,14)\\
    (0,5,6,7,12,13,14)\\
    (0,9,10,11,12,13,14)}\\   
    \hline
    $k=8$ &  &  & (0,1,2,3,4,5,6,7)  & 
    \makecell{(0,1,2,3,4,5,6,7) \\ (0,1,2,3,5,6,8,9) \\ (0,1,2,4,5,7,8,9) \\ (0,3,4,5,6,7,8,9)} & 
    \makecell{(0,1,2,3,4,5,6,7) \\ (0,1,2,4,6,7,9,11) \\ (0,1,3,5,6,8,10,11) \\ (0,5,6,7,8,9,10,11)} & 
    \makecell{(0,1,2,3,4,5,6,7) \\ (0,1,2,3,8,9,10,11) \\ (0,1,3,5,7,9,11,13) \\
    (0,1,4,5,8,9,12,13)\\
    (0,2,3,6,7,10,11,14)\\
    (0,2,4,6,8,10,12,14)\\
    (0,4,5,6,7,12,13,14)\\
    (0,8,9,10,11,12,13,14)}\\   
    \hline
\end{tabular}
\caption{MDS codes of length $q$ over $\mathbb{F}_q$.}
\label{MDS codes}
\end{table}

\section{Extended codes of $C(I)$}\label{sec-extended code}
In this section, we study the extended codes of the code discussed in the previous section. We explicitly derive parity check matrices and establish necessary and sufficient  MDS conditions for these extended codes.

\begin{definition}\cite{Wu2024}
     Let $w=(w_1,w_2,\dots,w_n)$ be a non-zero element in $\mathbb{F}_q^n$ and $C$ be an $[n,k,d]$ code over $\mathbb{F}_q$. Then 
$$\overline{C}(w)=\left \{ (c_1,c_2,\dots,c_n,c_{n+1}=\sum_{i=1}^n w_ic_i )|\ (c_1,c_2,\dots,c_n)\in C\right \}$$
is an $[n+1,k,\overline{d}]_q$ code with $\overline{d}=d$ or $\overline{d}=d+1$, called the extended code of $C$ with respect to $w$.
\end{definition}
 We say a code $C'$ is an extended code of $C$ if $C'=\overline{C}(w)$ for some non-zero $w\in \mathbb{F}_q^n$. If $G$ and $H$ are generator and parity-check matrices for $C$, then a generator and parity-check  matrix for $\overline{C}(w)$ are
$G_w=(G\ Gw^T)$ and $H_w=\begin{bmatrix}
    H& \bm{0}^T\\
    w&-1
\end{bmatrix}$.

The following lemma is an easy observation.
\begin{lemma}\cite[Lemma 5]{Wu2024}
\label{extendnonrs}
   If the extended code $\overline{C}(w)$ is monomial equivalent to a GRS code, then the original code $C$ is also monomial equivalent to a GRS code. 
\end{lemma} 

\subsection{First Extended Code}
Let $I=\{m_1,m_2,\dots,m_k\}\subseteq \{q-2,\dots,1,0\}$ with $m_1> m_2> \dots> m_k=0$, $k\ge 3$ and $\Lambda=\{\alpha_1,\alpha_2,\dots,\alpha_n\}\subseteq \mathbb{F}_q$ with $n>m_1$. Let $\bar{I}=\{0,1,2,\dots,m_1\}\setminus \{m_k,m_{k-1},\dots,m_2,m_1\}$. Define a matrix $G_1(I)$ as follows: 
\begin{align*}
     G_1(I)=\begin{bmatrix}
    \alpha_1^{m_k}&\alpha_2^{m_k} & \dots&\alpha_n^{m_k}& 0\\
    \alpha_1^{m_{k-1}}&\alpha_2^{m_{k-1}} & \dots&\alpha_n^{m_{k-1}}&0\\
    \vdots&\vdots&\vdots&\vdots&\vdots\\
    \alpha_1^{m_2}&\alpha_2^{m_2} & \dots&\alpha_n^{m_2}&0\\
    \alpha_1^{m_1}&\alpha_2^{m_1} & \dots&\alpha_n^{m_1}& 1\\
\end{bmatrix}_{k\times (n+1)}.
\end{align*}
We denote by $C_1(I)$ the code generated by $G_1(I)$.

\begin{proposition} \label{prop-ext-1}
 The code $C_1(I)=\overline{C(I)}(w)$ for some non-zero $w\in \mathbb{F}_q^n$, that is, $C_1(I)$ is an extended code of $C(I)$.   
\end{proposition}
\begin{proof}
 Denote  $v=[0,0,\dots,0,1]\in \mathbb{F}_q^k$.  Consider the system of linear equations obtained by $G(I)x^T=v^T$, where $x=(x_1,x_2,\dots,x_n)$. Since $G(I)$ is a full row rank matrix, there exists a nonzero solution $w$ (say), that is, $G(I)w^T=v^T$. Hence, $G_1(I)=(G(I)\ G(I)w^T)$, that is, $C_1(I)$ is extended code of $C(I)$ with respect to $w$.
\end{proof}
Next, we determine a parity check matrix for the code $C_1(I)$.
\begin{theorem}\label{parity-1}
    Let $u_i$'s be as in Eq. \eqref{ui} and $\Gamma_{i,l}$ as in Eq. \eqref{Gamma}.  Define a matrix $H_1(I)$ of order $(n-k+1)\times (n+1)$ 
    $$H_1(I)=\begin{bmatrix}
         u_1&u_2&\dots&u_n&0\\
u_1\alpha_1&u_2\alpha_2&\dots&u_n\alpha_n&0\\
u_1\alpha_1^2&u_2\alpha_2^2&\dots&u_n\alpha_n^2&0\\
\vdots&\vdots&\vdots&\vdots&\vdots\\
u_1\alpha_1^{n-m_1-2}&u_2\alpha_2^{n-m_1-2}&\dots&u_n\alpha_n^{n-m_1-2}&0\\
u_1\Gamma_{i,1}&u_2\Gamma_{i,2}&\dots&u_n\Gamma_{i,n} : i\in \bar{I}&0\\
u_1\alpha_1^{n-m_1-1}&u_2\alpha_2^{n-m_1-1}&\dots&u_n\alpha_n^{n-m_1-1}&-1
    \end{bmatrix}_{(n-k+1)\times (n+1)}.$$
  Then $H_1(I)$ is a parity check matrix for $C_1(I)$.
\end{theorem}
\begin{proof}
From Theorem \ref{parity-ci}, it is easy to see that the rows of $H_1(I)$ are linearly independent and all rows (except the last) are orthogonal to each row of $G_1(I)$. We claim the last row is also orthogonal to each row of $G_1(I)$. For $s\in\{m_2,m_3,\dots,m_k\}$, we have
\begin{align*}
    (\alpha_1^s,\alpha_2^s,\dots,\alpha_n^s,0)\cdot (u_1\alpha_1^{n-m_1-1},u_2\alpha_2^{n-m_1-1},\dots,u_n\alpha_n^{n-m_1-1},-1)=\sum_{t=1}^nu_t\alpha_t^{n-m_1-1+s}=0,
\end{align*}
by Lemma \ref{paritylemma} as $n-m_1-1+s\leq n-m_1-1+m_2\leq n-2$.
Also,
\begin{align*}
    (\alpha_1^{m_1},\alpha_2^{m_1},\dots,\alpha_n^{m_1},1)\cdot (u_1\alpha_1^{n-m_1-1},u_2\alpha_2^{n-m_1-1},\dots,u_n\alpha_n^{n-m_1-1},-1)=\sum_{t=1}^nu_t\alpha_t^{n-1}-1=0,
\end{align*}
by Lemma \ref{paritylemma}. This completes the proof.
\end{proof}

\begin{theorem}\label{ext-1}
    The code  $C_1(I)$ is MDS if and only if the Schur functions
\begin{align}
    &s_{m-\delta}(\beta_1,\beta_2,\dots,\beta_k)\neq 0 \label{mds1-1}\\
 \text{ and } &s_{m'-\delta'}(\beta_1,\beta_2,\dots,\beta_{k-1})\neq 0 \label{mds1-2}
\end{align}
for all $k$-subsets $\{\beta_1, \beta_2, \dots,\beta_k\} \subseteq \Lambda$, 
 where $m=(m_1,m_2,\dots,m_k)$, $m'=(m_2,\dots,m_k)$, $\delta=(k-1,k-2,\dots,1,0)$, and $\delta'=(k-2,\dots,1,0)$.
\end{theorem}
\begin{proof}
Using Lemma \ref{mdsnonsingular}, we show that every $k\times k$ submatrix of $G_1(I)$ is non-singular. Let $u=(0,0,\dots,1)^T$. Any $k\times k$ sub-matrix of $G_1(I)$ will be one of the following forms.
\begin{itemize}
\item  Let $D$ be a $k\times k $ sub-matrix of $G_1(I)$, which does not contain $u$ as a column.  Then $D$ is a sub-matrix of $G(I)$. Hence, $D$ is non-singular if and only if  Eq. \eqref{mds1-1} holds. 
\item Let $D$ be a $k\times k $ sub-matrix of $G_1(I)$, which contains $u$ as a column.  Then 
$$D=\begin{bmatrix}
    \beta_1^{m_k}&\beta_2^{m_k}& \dots&\beta_{k-1}^{m_k}&0\\
    \beta_1^{m_{k-1}}&\beta_2^{m_{k-1}}& \dots&\beta_{k-1}^{m_{k-1}}&0\\
    \vdots &\vdots &\dots&\vdots&\vdots\\
    \beta_1^{m_{2}}&\beta_2^{m_{2}}& \dots&\beta_{k-1}^{m_{2}}&0\\
    \beta_1^{m_{1}}&\beta_2^{m_{1}}& \dots&\beta_{k-1}^{m_{1}}&1\\
\end{bmatrix}$$
for some $\{\beta_1,\beta_2,\dots,\beta_{k-1}\}\subset \Lambda$, and 
\begin{align*}
    \det(D)=& \begin{vmatrix}
        \beta_1^{m_k}&\beta_2^{m_k}& \dots&\beta_{k-1}^{m_k}\\
    \beta_1^{m_{k-1}}&\beta_2^{m_{k-1}}& \dots&\beta_{k-1}^{m_{k-1}}\\
    \vdots &\vdots &\dots&\vdots\\
    \beta_1^{m_{2}}&\beta_2^{m_{2}}& \dots&\beta_{k-1}^{m_{2}}\\
    \end{vmatrix}\\
    =& \left (\prod_{1\leq i<j\leq k-1}(\beta_j-\beta_i)\right )\cdot s_{m'-\delta'}(\beta_1,\beta_2,\dots,\beta_{k-1})
\end{align*}
by Eq. \eqref{schur-eq}, where $m'=(m_2,m_3,\dots,m_k)$ and $\delta'=(k-2,k-3,\dots,1,0)$. Thus, $D$ is non-singular if and only if Eq. \eqref{mds1-2} holds.
\end{itemize}
This completes the proof.
\end{proof}

\begin{corollary}
Let $C_1(I)$ be an MDS code. Then $C_1(I)$ is non-GRS if $C(I)$ is non-GRS.   
\end{corollary}
\begin{proof}
    The proof follows directly from Lemma \ref{extendnonrs}.
\end{proof}

\begin{example}
Let $C(I)$ be the MDS $[10,3,8]$ code from Example \ref{q17}, with $q=17$, $n=10$, $\Lambda =\{1,2,4,5,6,11,12,13,15,16\}$ and  
$I=\{0, 1, 7\}$. 
Then $C_1(I)$ is a non-GRS MDS $[11,3,9]_{17}$ code. 
\end{example}

\begin{example}
Let $C(I)$ be the MDS $[9,3,7]$ code from Example \ref{q17-2}, with 
     $q=17$, $n=9$ and $\Lambda =\{0,3,5,6,7,10,11,12,14\}= \{0\}\cup \{\text{nonsquares in} \ {\mathbb F}_q\}$. 
    For $I=\{0, 1, 6\}$ and $I=\{0, 5, 6\}$, the code $C_1(I)$ is a non-GRS MDS $[10,3,8]_{17}$ code.
\end{example}

\begin{example}
Let $C(I)$ be the MDS $[11,3,9]$ code from Example \ref{q17-3}, with 
     $q=17$, $n=11$, $\Lambda=\{0,1,2,3,5,6,11,12,14,15,16\}$, and $I=\{0, 1, 10\}$. Then the code $C_1(I)$ is a non-GRS MDS $[12,3,10]_{17}$ code.
\end{example}

The duals of the above codes yield non-GRS MDS codes with parameters $[11,8,4]_{17}$, $[10,7,4]_{17}$, and $[12,9,4]_{17}$.

\subsection{Second Extended Code}

Let $I=\{m_1,m_2,\dots,m_k\}\subseteq \{q-2,\dots,1,0\}$ with $m_1> m_2> \dots> m_k=0$, $k\ge 3$ and $\Lambda=\{\alpha_1,\alpha_2,\dots,\alpha_n\}\subseteq \mathbb{F}_q$ with $n>m_1$. Let $\bar{I}=\{0,1,2,\dots,m_1\}\setminus \{m_k,m_{k-1},\dots,m_2,m_1\}$. For $\xi\in \mathbb{F}_q$, define a matrix $G_2(I)$ as follows: 
\begin{align*}
     G_2(I)=\begin{bmatrix}
    \alpha_1^{m_k}&\alpha_2^{m_k} & \dots&\alpha_n^{m_k}& 0&0\\
    \alpha_1^{m_{k-1}}&\alpha_2^{m_{k-1}} & \dots&\alpha_n^{m_{k-1}}&0&0\\
    \vdots&\vdots&\vdots&\vdots&\vdots&\vdots\\
    \alpha_1^{m_3}&\alpha_2^{m_3} & \dots&\alpha_n^{m_3}&0&0\\
    \alpha_1^{m_2}&\alpha_2^{m_2} & \dots&\alpha_n^{m_2}&0&1\\
    \alpha_1^{m_1}&\alpha_2^{m_1} & \dots&\alpha_n^{m_1}& 1&\xi \\
\end{bmatrix}_{k\times (n+2)}.
\end{align*}
We denote by $C_2(I)$ the code generated by $G_2(I)$.  

\begin{proposition}
 The code $C_2(I)=\overline{C_1(I)}(w)$ for some non-zero $w\in \mathbb{F}_q^{n+1}$, that is, $C_2(I)$ is an extended code of $C_1(I)$.  
\end{proposition}
\begin{proof}
 The proof follows similar to the proof of Proposition \ref{prop-ext-1}   
\end{proof}

Now, we explicitly determine a parity check matrix for code $C_2(I)$.

\begin{theorem}
    Let $u_i$'s be as in Eq. \eqref{ui} and $\Gamma_{i,l}$ as in Eq. \eqref{Gamma}.  Define a matrix $H_2(I)$ of order $(n-k+2)\times (n+2)$ 
    $$H_2(I)=\begin{bmatrix}
         u_1&u_2&\dots&u_n&0&0\\
u_1\alpha_1&u_2\alpha_2&\dots&u_n\alpha_n&0&0\\
u_1\alpha_1^2&u_2\alpha_2^2&\dots&u_n\alpha_n^2&0&0\\
\vdots&\vdots&\vdots&\vdots&\vdots&\vdots\\
u_1\alpha_1^{n-m_1-2}&u_2\alpha_2^{n-m_1-2}&\dots&u_n\alpha_n^{n-m_1-2}&0&0\\
u_1\Gamma_{i,1}&u_2\Gamma_{i,2}&\dots&u_n\Gamma_{i,n} : i\in \bar{I}&0&0\\
u_1\alpha_1^{n-m_1-1}&u_2\alpha_2^{n-m_1-1}&\dots&u_n\alpha_n^{n-m_1-1}&-1& 0\\
u_1\alpha_1^{n-m_2-1}&u_2\alpha_2^{n-m_2-1}&\dots&u_n\alpha_n^{n-m_2-1}&A& -1\\
    \end{bmatrix}_{(n-k+2)\times (n+2)},$$
    where $A=\xi - S_{m_1-m_2}$.
  Then $H_2(I)$ is a parity check matrix for $C_2(I)$.
\end{theorem}
\begin{proof}
From Theorem \ref{parity-1}, it is easy to see that the rows of $H_2(I)$ are linearly independent and all rows (except the last) are orthogonal to each row of $G_2(I)$. For $l\in \{m_3,m_4,\dots,m_k\}$, we have
\begin{align*}
(\alpha_1^l,\alpha_2^l,\dots,\alpha_n^l,0,0)\cdot(  u_1\alpha_1^{n-m_2-1},u_2\alpha_2^{n-m_2-1},\dots,u_n\alpha_n^{n-m_2-1},A,-1)=\sum_{t=1}^nu_t\alpha_t^{n-1-m_2+l}=0,
\end{align*}
by Lemma \ref{paritylemma} as $n-1-m_2+l\leq n-1-(m_2-m_3)\leq n-2$.

Also, 
\begin{align*}    (\alpha_1^{m_2},\alpha_2^{m_2},\dots,\alpha_n^{m_2},0,1)&\cdot(  u_1\alpha_1^{n-m_2-1},u_2\alpha_2^{n-m_2-1},\dots,u_n\alpha_n^{n-m_2-1},A,-1)\\
    &=\sum_{t=1}^nu_t\alpha_t^{n-1}-1\\
    &=S_{0}-1=0,
\end{align*}
and 
\begin{align*}
    (\alpha_1^{m_1},\alpha_2^{m_1},\dots,\alpha_n^{m_1},1,\xi)&\cdot(  u_1\alpha_1^{n-m_2-1},u_2\alpha_2^{n-m_2-1},\dots,u_n\alpha_n^{n-m_2-1},A,-1)\\&=\sum_{t=1}^nu_t\alpha_t^{n+m_1-m_2-1}+A-\xi \\
    &=S_{m_1-m_2}+A-\xi =0,
\end{align*} 
by Lemma \ref{paritylemma}. This completes the proof. 
\end{proof}

\begin{theorem}
  The code  $C_2(I)$ is MDS if and only if the Schur functions 
\begin{align}
    &s_{m-\delta}(\beta_1,\beta_2,\dots,\beta_k)\neq 0 \label{mds2-1},\\
  &s_{m'-\delta'}(\beta_1,\beta_2,\dots,\beta_{k-1})\neq 0 \label{mds2-2},\\
&s_{m'''-\delta''}(\beta_1,\beta_2,\dots,\beta_{k-2})\neq 0\label{mds2-3},\\
  \text{ and }& 
  \xi s_{m'-\delta'}(\beta_1,\beta_2,\dots,\beta_{k-1}) -s_{m''-\delta'}(\beta_1,\beta_2,\dots,\beta_{k-1})\neq 0    \label{mds2-4}
\end{align}
for all $k$-subsets $\{\beta_1, \beta_2, \dots,\beta_k\} \subseteq \Lambda$,  
 where $m=(m_1,m_2,\dots,m_k)$, 
 $m'=(m_2,\dots,m_k)$, 
 $m''=(m_1,m_3,m_4\dots,m_k)$, 
 $m'''=(m_3,m_4,\dots,m_k)$,  
 $\delta=(k-1,k-2,\dots,1,0)$, $\delta'=(k-2,\dots,1,0)$ and $\delta''=(k-3,k-4,\dots, 1,0)$.  
\end{theorem}
\begin{proof}
By Lemma \ref{mdsnonsingular}, it is sufficient to show that each $k\times k$ submatrix of $G_2(I)$ is non-singular. Let $u=(0,0,\dots,1)^T$ and $v=(0,0,\dots,1,\xi)^T$. Then possible $k\times k$ sub-matrices of $G_2(I)$ are :  

\begin{itemize} 
\item 
If $D$ is $k\times k$ sub-matrix of $G_2(I)$ which does not contain $u$ and $v$, then $D$ is a sub-matrix of $G(I)$. Hence, $D$ is non-singular if and only if Eq. \eqref{mds2-1} holds. 
 
\item  
If $D$ is a $k\times k$ sub-matrix of $G_2(I)$ which  contains $u$ and $k-1$ columns of $G(I)$, then $D$ is a sub-matrix of $G_1(I)$. Hence, $D$ is non-singular if and only if Eq. \eqref{mds2-2} holds. 
 
\item 
If $D$ is a $k\times k$ sub-matrix of $G_2(I)$ which  contains $v$ and $k-1$ columns of $G(I)$, then  
 $$D=\begin{bmatrix}
    \beta_1^{m_k}&\beta_2^{m_k}& \dots&\beta_{k-1}^{m_k}&0\\
    \beta_1^{m_{k-1}}&\beta_2^{m_{k-1}}& \dots&\beta_{k-1}^{m_{k-1}}&0\\
    \vdots &\vdots &\dots&\vdots&\vdots\\
    \beta_1^{m_{2}}&\beta_2^{m_{2}}& \dots&\beta_{k-1}^{m_{2}}&1\\
    \beta_1^{m_{1}}&\beta_2^{m_{1}}& \dots&\beta_{k-1}^{m_{1}}&\xi\\
\end{bmatrix}$$
for some $\{\beta_1,\beta_2,\dots,\beta_{k-1}\}\subset \Lambda$. 

And,
\begin{align*}
   \det(D)=&\xi \begin{vmatrix}
    \beta_1^{m_k}&\beta_2^{m_k}& \dots&\beta_{k-1}^{m_k}\\
    \beta_1^{m_{k-1}}&\beta_2^{m_{k-1}}& \dots&\beta_{k-1}^{m_{k-1}}\\
    \vdots &\vdots &\dots&\vdots\\
    \beta_1^{m_{3}}&\beta_2^{m_{3}}& \dots&\beta_{k-1}^{m_{3}}\\
    \beta_1^{m_{2}}&\beta_2^{m_{2}}& \dots&\beta_{k-1}^{m_{2}}\\
\end{vmatrix}  - \begin{vmatrix}
    \beta_1^{m_k}&\beta_2^{m_k}& \dots&\beta_{k-1}^{m_k}\\
    \beta_1^{m_{k-1}}&\beta_2^{m_{k-1}}& \dots&\beta_{k-1}^{m_{k-1}}\\
    \vdots &\vdots &\dots&\vdots\\
    \beta_1^{m_{3}}&\beta_2^{m_{3}}& \dots&\beta_{k-1}^{m_{3}}\\
    \beta_1^{m_{1}}&\beta_2^{m_{1}}& \dots&\beta_{k-1}^{m_{1}}\\
\end{vmatrix}\\
=&\left (\prod_{1\leq i<j\leq k-1}(\beta_j-\beta_i)\right )\cdot [\xi s_{m'-\delta'}(\beta_1,\beta_2,\dots,\beta_{k-1}) -s_{m''-\delta'}(\beta_1,\beta_2,\dots,\beta_{k-1})],
\end{align*}
using Eq. \eqref{schur-eq}, where $m'=(m_2,m_3,\dots,m_k)$, $m''=(m_1,m_3,m_4,\dots,m_k)$, and $\delta'=(k-2,k-3,\dots,1,0)$.
Thus, $D$ is non-singular if and only if Eq. \eqref{mds2-4} holds. 

\item 
If $D$ is a $k\times k$ sub-matrix of $G_2(I)$ which contains $u$, $v$ and $k-2$ columns of $G(I)$, then 
 $$D=\begin{bmatrix}
    \beta_1^{m_k}&\beta_2^{m_k}& \dots&\beta_{k-2}^{m_k}&0&0\\
    \beta_1^{m_{k-1}}&\beta_2^{m_{k-1}}& \dots&\beta_{k-2}^{m_{k-1}}&0&0\\
    \vdots &\vdots &\dots&\vdots&\vdots&\vdots\\
    \beta_1^{m_{3}}&\beta_2^{m_{3}}& \dots&\beta_{k-2}^{m_{3}}&0&0\\
    \beta_1^{m_{2}}&\beta_2^{m_{2}}& \dots&\beta_{k-2}^{m_{2}}&0&1\\
    \beta_1^{m_{1}}&\beta_2^{m_{1}}& \dots&\beta_{k-2}^{m_{1}}&1&\xi\\
\end{bmatrix}$$
for some $\{\beta_1,\beta_2,\dots,\beta_{k-2}\}\subset \Lambda$.
We determine the determinant of $D$ by expanding via the second last column $u$, we get
\begin{align*}
    \det(D)=& (-1)^{k+(k-1)} \begin{vmatrix}
    \beta_1^{m_k}&\beta_2^{m_k}& \dots&\beta_{k-2}^{m_k}&0\\
    \beta_1^{m_{k-1}}&\beta_2^{m_{k-1}}& \dots&\beta_{k-2}^{m_{k-1}}&0\\
    \vdots &\vdots &\dots&\vdots&\vdots\\
    \beta_1^{m_{3}}&\beta_2^{m_{3}}& \dots&\beta_{k-2}^{m_{3}}&0\\
    \beta_1^{m_{2}}&\beta_2^{m_{2}}& \dots&\beta_{k-2}^{m_{2}}&1\\
\end{vmatrix}\\ \\
=& (-1)^{k+(k-1)} \begin{vmatrix}
    \beta_1^{m_k}&\beta_2^{m_k}& \dots&\beta_{k-2}^{m_k}\\
    \beta_1^{m_{k-1}}&\beta_2^{m_{k-1}}& \dots&\beta_{k-2}^{m_{k-1}}\\
    \vdots &\vdots &\dots&\vdots\\
    \beta_1^{m_{3}}&\beta_2^{m_{3}}& \dots&\beta_{k-2}^{m_{3}}\\
\end{vmatrix}\\
=& -\left (\prod_{1\leq i<j\leq k-2}(\beta_j-\beta_i)\right )\cdot s_{m'''-\delta''}(\beta_1,\beta_2,\dots,\beta_{k-2}),
\end{align*}
 by Eq. \eqref{schur-eq}, where $m'''=(m_3,m_4,\dots,m_k)$ and $\delta''=(k-3,k-4,\dots, 1,0)$. Thus, $D$ is non-singular if and only if Eq. \eqref{mds2-3} holds.

\end{itemize}
This completes the proof.
\end{proof}

\begin{corollary}
Let $C_2(I)$ be an MDS code. Then $C_2(I)$ is non-GRS if $C(I)$ is non-GRS.   
\end{corollary}
\begin{proof}
    The proof follows directly from Lemma \ref{extendnonrs}.
\end{proof}

\begin{example}
Let $C(I)$ be the MDS $[10,3,8]$ code from Example \ref{q17}, with $q=17$, $n=10$, $\Lambda =\{1,2,4,5,6,11,12,13,15,16\}$ and  
$I=\{0, 1, 7\}$. 
If $\xi=3$, then $C_2(I)$ is a non-GRS MDS $[12,3,10]_{17}$ code. Furthermore, the dual of $C_2(I)$ is also a non-GRS MDS code with parameters $[12,9,4]_{17}$. 
\end{example}

\section{Conclusion}\label{conclusion}
In \cite{Abdukhalikov2025nonrs,abdukhalikov2026,Jin2016,Li2024,Roth1989,Wu2024,Zhi2025}, the authors primarily investigated the construction and characterization of MDS codes that are not equivalent to GRS codes by deleting one or two rows from the generator matrices of RS codes and considering their extended variants. In this work, we generalized these approaches by investigating codes obtained by deleting an arbitrary number of rows from the generator matrices of RS codes. For the resulting codes, we explicitly determined parity-check matrices and established necessary and sufficient conditions for the MDS property. Furthermore, under suitable assumptions, we derived sufficient conditions for the constructed MDS codes to be non-GRS by analyzing the dimensions of their Schur squares. We also investigated two classes of extended codes arising from these constructions and established necessary and sufficient conditions for them to be MDS. Several explicit examples are presented to illustrate the proposed constructions that yield non-GRS MDS codes. Thus, our work provides a unified, more general framework that encompasses and extends several existing constructions of MDS codes based on modifications to the generator matrices of Reed-Solomon codes.

\section*{Acknowledgment}
K. Abdukhalikov was supported by UAEU-AUA grant G00005533, and G. K. Verma was financially supported by the ANRF-NPDF grant PDF/2025/002309.	
The authors would like to thank Z. Liang for pointing out some inaccuracies in the previous version of the paper.

\bibliographystyle{abbrv}
	\bibliography{ref}

\end{document}